\documentclass[sigconf]{acmart-primary/acmart}
\AtBeginDocument{
  }

\copyrightyear{2026}
\acmYear{2026}
\setcopyright{cc}
\setcctype{by}
\acmConference[CIKM '26]{Proceedings of the 35th ACM International Conference on Information and Knowledge Management}{November 07--11, 2026}{Rome, Italy}
\acmBooktitle{Proceedings of the 35th ACM International Conference on Information and Knowledge Management (CIKM '26), November 07--11, 2026, Rome, Italy}
\acmDOI{10.1145/3799682.3840614}
\acmISBN{979-8-4007-2539-5/2026/11}

\usepackage{dsbda-style}

\usepackage{amsthm}

\theoremstyle{remark}
\newtheorem{remark}{Remark}

\usepackage{subcaption}  
\usepackage{algorithm}  
\usepackage[noend]{algpseudocode}  
\usepackage{placeins}

\algnewcommand{\Break}{\textbf{break}}  

\usepackage{soul}  
\soulregister{\cite}{7}  
\soulregister{\ref}{7}

\definecolor{mygreen}{rgb}{0.4, 0.549019608, 0.31372549}
\definecolor{myyellow}{rgb}{0.866666667, 0.866666667, 0.0}
\definecolor{myblue}{rgb}{0.0, 0.0862745098, 0.549019608}
\definecolor{mypink}{rgb}{1.0, 0.639215686, 0.639215686}

\definecolor{pos}{rgb}{0.133333333, 0.545098039, 0.133333333}
\definecolor{neg}{rgb}{1.0, 0.270588235, 0.0}

\definecolor{commentgray}{rgb}{0.4, 0.4, 0.4}

\definecolor{matplotlibgray}{rgb}{0.501960784, 0.501960784, 0.501960784}

\newcommand{\powerset}{\mathcal{P}}

\newcommand{\InlineComment}[1]{
  {\color{commentgray}\sffamily\(\triangleright\) #1}
}

\title[Condensed Multi-Level Bisimulation Graph Summaries]{A Theoretical Framework and Efficient Algorithm for Computing 
Condensed Multi-Level Bisimulation Graph Summaries}

\author{Ruud van Bakel}
\email{r.van.bakel@vu.nl}
\orcid{0000-0002-6891-5237}
\affiliation{
  \institution{Vrije Universiteit Amsterdam}
  \city{Amsterdam}
  \country{The Netherlands}
}

\author{Till Blume}
\email{till.blume@de.ey.com}
\orcid{0000-0001-6970-9489}
\affiliation{
  \institution{Ernst \& Young GmbH WPG – R\&D}
  \city{Berlin}
  \country{Germany}
}

\author{Michael Cochez}
\email{michael.cochez@abo.fi}
\orcid{0000-0001-5726-4638}
\affiliation{
  \institution{ELLIS Institute Finland}
  \city{Espoo}
  \country{Finland}
}
\affiliation{
  \institution{Åbo Akademi University}
  \city{Turku}
  \country{Finland}
}

\authornote{This work has received funding from the European Union under the CEREBRA-AI project (Grant Agreement No. 101299046). Views and opinions expressed are, however, those of the author(s) only and do not necessarily reflect those of the European Union or the European Health and Digital Executive Agency (HaDEA). Neither the European Union nor HaDEA can be held responsible for them.
We acknowledge CSC, Finland for awarding this project access to the LUMI supercomputer, owned by the EuroHPC Joint Undertaking, hosted by CSC (Finland) and the LUMI consortium through CSC, Finland.
}
\author{David Richerby}
\email{David.Richerby@essex.ac.uk}
\orcid{0000-0003-1062-8451}
\affiliation{
  \institution{University of Essex}
  \city{Colchester}
  \country{United Kingdom}
}

\author{Ansgar Scherp}
\email{ansgar.scherp@uni-ulm.de}
\orcid{0000-0002-2653-9245}
\affiliation{
  \institution{Ulm University}
  \city{Ulm}
  \country{Germany}
}
\authornote{This research is co-funded by the CodeInspector project (No. 504226141) of the DFG.}


\begin{document}

\begin{abstract}
    Summary graphs have shown to be a valuable tool in graph analysis and processing, with applications in query optimization, retrieval, and visualization, among others.
    Many summarization approaches are based on the concept of stratified bisimulation, which determines vertex equivalence based on outgoing paths of length~$k$.
    Summaries based on bisimulation typically also store information about all paths of length less than~$k$, and thus explicitly encode the $1, 2, \dots, k$ 
    bisimulations.
    To this end, we introduce \emph{condensed summaries}: a formal model for representing stratified bisimulations in a compact manner. By leveraging repeating structures between consecutive bisimulation levels, condensed summaries represent all levels of bisimulation up to some~$k$, while containing $O(|V|)$ vertices, independent of~$k$.
    We also prove that condensed summaries are equivalent to an established, uncondensed representation.
    Furthermore, we provide an algorithm for computing condensed summaries, along with an optimization that can yield a 20-fold speed-up.
    To demonstrate the efficacy of our model and algorithm, we provide experimental results on various edge-labelled graphs with up to 28~billion edges and a bisimulation depth of up to 4,757. All experiments successfully reached full bisimulation in less than 10 hours, while those with up to 1~billion edges only took minutes or even seconds, with no more than 64\,GiB of memory. The resulting summaries were all substantially smaller than the original graphs, sometimes with a 95\% reduction in vertices and edges.
    Code is available at: \url{https://github.com/R-van-Bakel/Multi-Summaries}.
\end{abstract}

\maketitle

\section{Introduction}

\begin{figure*}
    \centering
    \includegraphics[width=1\textwidth]{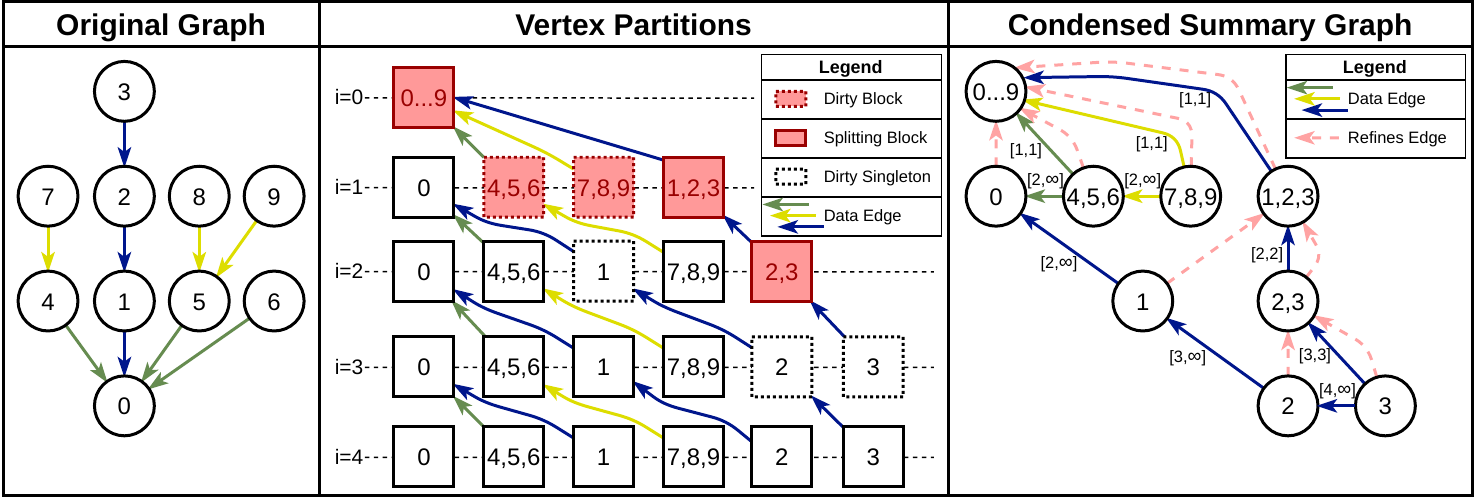}    
    \caption{\emph{Left:} The original graph with three relation types (\emph{\textcolor{mygreen}{green}}, \emph{\textcolor{myyellow}{yellow}}, and \emph{\textcolor{myblue}{blue}}) and no vertex labels.\\\emph{Middle:} Vertex partitions linked by \textbf{data edges}. Level 0 corresponds to a partition by vertex type (see Algorithm~\ref{alg:zero_initialization}), in this case $\{\{V\}\}$. Each subsequent level further refines the previous partition via \texorpdfstring{$k$}{k}-bisimulation until a fixed point is reached (see Section~\ref{sec:prelim:bisimulation}). Data edges connect blocks in consecutive levels by how their vertices are connected in the original graph (see step~\ref{def:condensed_edges} of Definition~\ref{def:condensed_summary}). \textbf{Dirty} and \textbf{splitting blocks} have to be checked for refinement, with the latter actually refining (see Section~\ref{subsec:dirty_blocks}).
    These connected partitions closely resemble the summary of Blume \etal~\cite{DBLP:journals/tcs/BlumeRS21} and our uncondensed summary (see Section~\ref{sec:uncondensed}).\\\emph{Right:} Our condensed summary. Vertices correspond to unique blocks in the vertex partitions. The ``\texttt{refines}'' edges (\emph{\textcolor{mypink}{pink, dashed}}) connect vertices to the vertex they got refined from. Note that \textbf{data edges} now have an associated interval of bisimulation levels, as defined in step~\ref{def:intervals} of Definition~\ref{def:condensed_summary}. In this case, the condensed summary has fewer vertices than the original graph and as many (data) edges. Section~\ref{sec:condensed} describes the condensed summary, while Section~\ref{sec:algorithm} shows how we compute it.}
    \label{fig:summary_example}
\end{figure*}

Bisimulation is an equivalence between the vertices of labelled graphs~\cite{Mil1989:concurrency}.
Traditionally, these graphs have been labelled transition systems, in which vertices correspond to some system's states and labels on the directed edges denote actions or inputs that transform one state into another~\cite{BCMS2001:infinite_verification}.
We give full definitions in Section~\ref{sec:prelim:bisimulation} but, informally, vertices (states) $u$ and $v$ are bisimilar if they have the same set of labels on their outgoing edges, and further, if we can follow an edge labelled $\ell$ from $u$ to $u'$, then there exists an edge with label $\ell$ from $v$ to some node $v'$, where $u'$ and $v'$ are also bisimilar.
Applications of bisimulation include model checking and minimization of automata and transition systems~\cite{PS1990:CCS-equivalence, FV1999:bisimulation-model-checking, AHK2007:bisimulation-minimization}.

Our approach to bisimulation is informed by graph summarization.
The goal of graph summarization is to produce graph summaries -- succinct representations of large graphs -- such that the tasks we wish to perform on the original graph can be performed either exactly or approximately on the summary, faster than on the original graph itself~\cite{DBLP:journals/tgdk/ScherpRBCR23,DBLP:journals/vldb/CebiricGKKMTZ19}.
This is particularly relevant to very large-scale graphs, such as graph databases and knowledge graphs on the web.
Applications of graph summarization include semantic entity retrieval~\cite{DBLP:conf/www/CiglanNH12}, query cardinality computation~\cite{DBLP:conf/icde/NeumannM11}, data source search~\cite{DBLP:journals/ws/KonrathGSS12} and, more recently, training neural networks~\cite{GBC2022:RGCN-summarization}.
For more detail, see \cite{DBLP:journals/tcs/BlumeRS21} and the surveys~\cite{DBLP:journals/vldb/CebiricGKKMTZ19,
DBLP:journals/tgdk/ScherpRBCR23}.

Bisimulation is a natural candidate for a summary model as vertices are likely lead to the same computational output if they have the same patterns of connection 
to other vertices that have the same patterns of connection, and so on.
Consequently, it has been observed~\cite{DBLP:journals/tgdk/ScherpRBCR23, DBLP:conf/gg/RauRS23} that many of the summary models in the literature are based on stratified bisimulation.
For example, attribute collection~\cite{CPCDT2012:RDF_summary}, LODex~\cite{lodex2015}, Loupe~\cite{loupe2015}, and SchemEX~\cite{DBLP:conf/kcap/GottronSKP13,DBLP:journals/ws/KonrathGSS12} are variants of $1$-bisimulation, while the $A(k)$-index~\cite{DBLP:conf/icde/KaushikSBG02} and $T$-index~\cite{DBLP:conf/icdt/MiloS99}, and the unnamed models of Tran \etal~\cite{DBLP:journals/tkde/TranLR13} and Sch\"atzle \etal~\cite{DBLP:conf/sigmod/SchatzleNLP13} are variants of $k$-bisimulation, where $k$~can be chosen appropriately.

Summary graphs, as defined by Blume, Richerby and Scherp~\cite{DBLP:journals/tcs/BlumeRS21}, are layered graphs.
For summaries based on $k$-bisimulation, there is one layer of vertices corresponding to the equivalence classes of $i$-bisimulation, for each $i\in\{0, \dots, k\}$.
These summary graphs can however, have up to $O(kn)$ vertices for a graph with only $n$~vertices.
However, often vertices stay equivalent in consecutive bisimulation levels.
Here, the summary graph contains multiple vertices that represent the same equivalence class, albeit at different levels, and these vertices have very similar connections.

To avoid this redundancy, we introduce \emph{condensed summaries}.
Instead of the layered structure of~\cite{DBLP:journals/tcs/BlumeRS21}, the condensed summary graph for $k$-bisimulation has one vertex for each equivalence class that appears at any level of bisimulation.
Similarly to the uncondensed summary, we add edges between equivalence classes that appear at consecutive levels.
This encodes how concepts semantically relate to each other across different levels of bisimulation. 
These edges are labelled with the levels of bisimulation at which they exist (it would be equivalent to label the vertices in this way).
It turns out that if we also keep track of how sets refine between consecutive levels, we can recover the uncondensed summary from the condensed one.
This representation now has $O(n)$ vertices, independent of the number~$k$.
Figure~\ref{fig:summary_example} gives an example of this condensed summary.

We describe our algorithm for computing condensed summaries, along with a \emph{dirty block} optimization, and present the results of applying it to several large graphs with up to 28 billion labelled edges.
In all cases, the summary is smaller than the original graph, with over $95\%$ fewer vertices and over $70\%$ fewer edges in most cases.
This is true even with $k$ in the thousands.

In summary, our contributions are:

\begin{itemize}
    \item A \textbf{compact representation} of all levels of a stratified graph bisimulation up to full bisimulation (Section~\ref{sec:condensed}),
    \item \textbf{Proofs} of $O(n)$ size bounds and of equivalence to an uncondensed representation (Section~\ref{sec:condensed}),
    \item A \textbf{scalable algorithm} for computing our representation using a dirty-block optimization (Section~\ref{sec:algorithm}),
    \item \textbf{Experiments} on various graphs with up to 28 billion labelled edges (Section~\ref{sec:experimental_apparatus}).
\end{itemize}

\section{Preliminaries}
\label{sec:preliminaries}

\subsection{Semantic Graphs}
\label{sec:semantic_graphs}
We consider graphs with vertex and edge labels, and refer to such graphs as \emph{semantic graphs} or \emph{data graphs}. 
The datasets we use in Section~\ref{sec:experimental_apparatus} are semantic graphs, which we formally define as follows:

\begin{definition}[Semantic Graph]
\label{defn:semantic-graph}
    Let $\Sigma_V$ and $\Sigma_E$ be sets of labels, for vertices and edges, respectively.
    A \emph{semantic graph} is a finite, directed, labelled graph $G=(V,E,\ell_V,\Sigma_E)$.
    $V$ is the set of vertices,
    $E\subseteq V\times \Sigma_E \times V$ is the edge relation, and the function $\ell_V\colon V\to \powerset(\Sigma_V)$ applies a set of labels to each vertex.
    In an edge $(s,p,o)$, we say that $s$ is in \emph{subject position} and $o$ is in \emph{object position}.
\end{definition}

This definition is essentially a hybrid between labelled property graphs (LPGs)~\cite{DBLP:journals/csur/AnglesABHRV17,DBLP:conf/www/CiglanNH12} and RDF graphs~\cite{w3c-rdf}.
We use edge triples, as in RDF graphs, but use a vertex labelling function, as in LPGs.
Conversely, LPGs represent edges as pairs in $V\times V$, while RDF graphs use edges $(v,\texttt{rdf:type}, \ell)$ to denote that vertex~$v$ has label~$\ell$.
We note that semantic graphs are not multigraphs: for given vertices $s,o\in V(G)$ and label $p\in\Sigma_E$, there is at most one edge $(s,p,o)$.
However, there may be edges $(s,p,o)$ and $(s,p',o)$ with $p\neq p'$. 

\subsection{Stratified Forward Bisimulation}
\label{sec:prelim:bisimulation}
We focus on a popular family of summary graphs based on bisimulation~\cite{DBLP:journals/tcs/BlumeRS21}.
Recall that a \emph{partition} of a set $X$ is a family of pairwise-disjoint, non-empty sets $Y=\{Y_1, \dots, Y_\ell\}$ for some~$\ell$, such that $\bigcup_{1\leq i\leq \ell} Y_i = X$.
We refer to the sets $Y_1, \dots, Y_\ell$ as \emph{blocks} of the partition.
Let $Y = \{Y_1, \dots, Y_\ell\}$ and $Z=\{Z_1, \dots, Z_m\}$ be partitions of the same set~$X$. 
$Z$~\emph{refines} $Y$ if for all~$i$, there is a~$j$ such that $Z_i\subseteq Y_j$.
Note that since $Y$~is a partition, there is, in fact, a unique~$i$ such that $Z_j \subseteq Y_i$.
Bisimulation computes such partitions given constraints on the vertices and edges. 
Common constraints consider the labels of the vertices, the edges' labels, the edges' directionality, etc.~\cite{DBLP:journals/tcs/BlumeRS21}.
A stratified forward bisimulation, or forward $k$-bisimulation, is defined as a partition.
The partition blocks consist of vertices with the same labels and are equivalent based on their outgoing edges.

\begin{definition}[Stratified forward bisimulation]
    \label{def:edge-labelled-fw-bisimulation}
    The \emph{edge-labelled and vertex-labelled forward \( k \)-bisimulation}, denoted as $B_{k}=B_k(G)$ with $k \in \mathbb{N}$, is a partition on the vertices of the graph~$G$.
    It is defined recursively as follows:
    \begin{description}
        \item[Base case, $i=0$.] The initial partition $B_0$ groups vertices according to their labels, corresponding to the equivalence relation that puts $v\equiv w$ iff $\ell_V(v) = \ell_V(w)$.
        
        \item[Inductive step, $i \ge 1$.] The partition $B_{i}$ is obtained by refining the blocks of partition $B_{i-1}$. 
        Two vertices $u$ and $v$ are placed in the same block $b \in B_{i}$ if and only if:
        \begin{itemize}
            \item $u$ and $v$ are in the same block $c\in B_{i-1}$, and
            \item for every edge $(u, p, u') \in E$ there exists an edge $(v, p, v') \in E$ with $u'$ and~$v'$ in the same block $c'\in B_{i-1}$, and vice versa.
        \end{itemize}
    \end{description}
\end{definition}

Note that forward bisimulation is defined in terms of vertices' outgoing edges.
There are analogous notions of backward bisimulation, which uses incoming edges, and backward-forward bisimulation, which uses both. 
We will only consider forward bisimulation, which we will simply call ``bisimulation''.
However, our results can easily be adapted to backward and backward-forward bisimulation.

Only the first partition~$B_{0}$ directly uses vertex labels, while all further refinements use only edge labels.
However, $(k+1)$-bisimulation is a refinement of $k$-bisimulation, so vertex labels indirectly affect all levels.
Also, the partition $B_{k+1}$ depends only on~$G$ and $B_{k}$. Therefore, if $B_{k+1}=B_k$, then $B_j=B_k$ for all $j>k$.
Since $(k+1)$-bisimulation is a refinement of $k$-bisimulation, for every finite graph~$G$, there is a $k<|V|$ 
such that $B_k=B_{k+1}$ and this partition is known as full bisimulation.
Since $k$-bisimulation partitions the vertices of the graph~$G$, it can be used to define a graph summary model~\cite{DBLP:journals/tcs/BlumeRS21}.

\section{Uncondensed Summary for \texorpdfstring{$k$}{k}-Bisimulation}
\label{sec:uncondensed}

The definition of summary graph that we present here is essentially that of Blume \etal~\cite{DBLP:journals/tcs/BlumeRS21}, adapted specifically for summaries for $k$-bisimulation.
The vertices of the uncondensed summary graph correspond to bisimulation blocks.
There are two types of edges, denoting two kinds of connection between bisimulation blocks.
The first kind encodes the fact that each block of the $i$-bisimulation is defined by the labels of edges connecting vertices in each block to vertices in blocks of the $(i-1)$-bisimulation.
The second kind stores the fact that each block of the $i$-bisimulation is a refinement, \ie a (not always strict) subset, of some block of the $(i-1)$-bisimulation.

\begin{definition}[Uncondensed summary graph]
    \label{def:uncondensed_summary}
    Given a graph~$G$ and a natural number~$k$, the \emph{uncondensed summary} $U_k = U_k(G)$ is the following graph.
    Here, $B_i(G)$ is the partition, i.\,e., set of blocks, of the $i$-bisimulation.
    
    \begin{enumerate}
        \item \textbf{Summary Vertices.} For every $i\in\{0, \dots, k\}$, and every block $b \in B_i(G)$, $U_k$ contains a vertex $(b,i)$ representing the existence of block~$b$ at level~$i$ of the bisimulation;
        
        \item \textbf{Data Edges.} For every $i\in\{1, \dots, k\}$, every block $b \in B_i(G)$, every block $c \in B_{i-1}(G)$, and every $p\in \Sigma_E$, $U_k$ contains an edge $\big((b,i), p, (c,i-1)\big)$ iff there is an edge $(s,p,o)\in G$ for some $s\in b$ and some $o\in c$.\footnote{It follows from the definition of $k$-bisimulation that, if there is an edge $(s,p,o)$ for some $s\in b$ and $o\in c$, then every $s\in b$ has an edge with label~$p$ to~$c$.}
        
        \item \textbf{Refines Edges.} For every $i\in\{1, \dots, k\}$ and every block $b\in B_i(G)$, $U_k$ contains an edge
        \[\big((b,i), \texttt{refines}, (c,i-1)\big)\,,\]
        where $c$ is the unique block in $B_{i-1}(G)$ such that $b\subseteq c$.
    \end{enumerate}
\end{definition}

Note that data edges connect blocks from $i$ to $i-1$. If one wishes to recover quotient graphs instead, the \texttt{refines} edges can be used to map the subjects of data edges to their counterpart at $i-1$.

The graph currently is very redundant, as the same block often occurs in $B_i(G)$ for multiple values of $i$. 
For example, let $X \subset V(G)$ be the set of vertices in~$G$ that have no outgoing edges.
Since bisimulation distinguishes vertices based on their outgoing edges, this means that the set $X$~is a block of $B_i(G)$ for all $i>0$.
Thus, the uncondensed summary~$U_k$ contains vertices $(X,i)$ for all $i\in\{1, \dots, k\}$.
In other words, when a block~$b$ does occur at multiple levels of the bisimulation, there will be \texttt{refines} edges between the copies of this block at different levels.\footnote{Note that the uncondensed summary is essentially the FLUID summary of~\cite{DBLP:journals/tcs/BlumeRS21}.
The vertices corresponding to blocks of the $k$-bisimulation would be the primary vertices, and the other vertices are secondary.}
We wish to avoid such repetition in our summary.
This motivates our definition of the condensed summary in the next section.

\section{Condensed Summary}
\label{sec:condensed}

The following lemma shows that when a block exists at multiple levels of the bisimulation relation, those levels are consecutive. 

\begin{lemma}
    \label{lemma:consecutive-blocks}
    Let $G$ be a graph and let $b\subseteq V(G)$. Let $0\leq i<j$. 
    If $b\in B_i(G)$ and $b\in B_j(G)$, then $b\in B_a(G)$
    for all $a\in\{i, \dots, j\}$.
\end{lemma}
\begin{proof}
    \label{proof:lemma:consecutive-blocks}
    We may assume that $j>i+1$: otherwise, there is nothing to prove.
    Because each $B_{t+1}(G)$ ($i\leq t<j$) refines $B_t(G)$, there is a unique sequence $b_i \supseteq b_{i+1} \supseteq \dots\supseteq b_j$ where each $b_t\in B_t(G)$ and $b_j=b$.
    Because $b\in B_i$ and $B_i$ is a partition, every block in $B_i\setminus\{b\}$ is disjoint from~$b$.
    Therefore, $b_i=b$, which implies that $b_{i+1} = \dots = b_{j-1} = b$, so $b\in B_a(G)$ for all $a\in \{i, \dots, j\}$.
\end{proof}

We use this to compress our graph summary. 
Instead of having vertices $(b, i)$ for every bisimulation level~$i$ at which the block~$b$ occurs, we have a single vertex~$b$, denoting that the block~$b$ appears at some level~$B_i$.
By the lemma, if $b$~appears at multiple levels, they are consecutive, so it suffices to record the first and last level at which each block appears. 

With a view towards an intended application, it is more convenient to label the edges of the summary graph with an interval of bisimulation levels, rather than the vertices.
Thus, our summary graph is defined as follows.

\begin{definition}
    \label{def:condensed_summary}
    Let $G$ be a graph and let $k\geq 0$.
    The \emph{condensed summary} $S_k = S_k(G)$ is the following graph, in which edges are annotated with level intervals.
    \begin{enumerate}
        \item \textbf{Summary Vertices.} The set of vertices is the union of blocks over all bisimulation levels, \ie $V(S_k) = \bigcup_{0\leq i\leq k} B_i(G)$.
        
        \item \label{def:condensed_edges} \textbf{Data Edges.} For blocks $b$ and~$c$ and label $p\in P$, there is a \emph{data edge} $(b,p,c)$ in~$S_k$ if and only if:
        \begin{itemize}
            \item there is an edge $(s,p,o)\in G$ for some $s\in b$ and some $o\in c$ and
            \item there is some $i\geq 1$ such that $b\in B_i(G)$ and $c\in B_{i-1}(G)$.
        \end{itemize}

\item \label{def:intervals} \textbf{Level Intervals.} There is a labelling function $\lambda$ from data edges to integer intervals such that $\lambda(b, p, c) = [f,\ell]$, where
        \begin{align*}
            f &= \min\{i \mid b\in B_i(G) \text{ and } c\in B_{i-1}(G)\} \\
            \ell &= \max\{j\leq k \mid b\in B_j(G) \text{ and } c\in B_{j-1}(G)\}\,.
        \end{align*}
        When an edge has label $[f,\ell]$, we say that it \emph{exists} from level $f$ to level~$\ell$,\footnote{This terminology of using an interval of levels is motivated by Lemma~\ref{lemma:consecutive-blocks}.} after which it is considered \emph{terminated}.
        
        \item \label{def:refines_edges} \textbf{Refines Edges.}
        For each pair of blocks $b$ and~$c$ such that $b\subsetneq c$, and $b\in B_i(G)$ and $c\in B_{i-1}(G)$ for some~$i$, there is a \emph{refines edge} $(b,\texttt{refines},c)$ in~$S_k$. Refines edges have no related interval.
    \end{enumerate}
\end{definition}

It can be seen that the condensed summary is the result of merging all vertices of the uncondensed summary that denote the same block.
They are merged into a single vertex, which retains the edges of all the original vertices.
When an edge $(b,p,c)$ in the condensed summary exists from level~$f$ to level~$\ell$, then the block~$b$ must be in at least the partitions $B_f, \dots, B_{\ell}$ and $c$~must be in at least $B_{f-1}, \dots, B_{\ell-1}$.
Note, though, that $b$ may also be in partitions before $B_f$ and/or after $B_\ell$, and similarly~$c$.

\begin{lemma}
\label{lemma:reconstruction}	
    Let $k\geq 0$ and let $G$ be a graph with condensed summary $S_k(G)$. Given $S_k(G)$, we can reconstruct the uncondensed summary~$U_k(G)$.
\end{lemma} 
\begin{proof}
\label{proof:lemma:reconstruction}
    We first define some notation. For every vertex $b\in S$, let $E(b)$ be the set of edges in~$S$ that have $b$ in subject or object position.
    We now define functions $\mu,\nu\colon V(S)\to \mathbb{N}_{\geq 0}$ as follows. $\mu(b)$ and $\nu(b)$ are, respectively, the first and last level~$i$ such that an edge with endpoint~$b$ exists at level~$i$ in~$S$.
    We set $\mu(\emptyset)=0$ and $\nu(\emptyset)=k$. For non-empty~$b$, we set
    \begin{align*}
        \mu(b) &= \min\,\{f\mid \lambda(e) = [f,\ell] \text{ for some } \ell\text{ and some }e\in E(b)\}\\
        \nu(b) &= \max\,\{\ell\mid \lambda(e) = [f,\ell] \text{ for some } f \text{ and some }e\in E(b)\}\,.
    \end{align*}

    We construct a graph~$U'$ from the condensed summary~$S_k = S_k(G)$ as follows, and we will show that $U'=U_k(G)$. 
    The vertex set of~$U'$ is the set of pairs $(b,i)$ where $b \in V(S_k)$ and $\mu(b)\leq i\leq \nu(v)$.
    The edge set of~$U'$ is the set of triples $((b,i), p, (c,i-1))$ such that an edge $(b,p,c)$ exists in the condensed summary $E(S_k)$ and $i\in\lambda(b,p,c)$ (considering $\lambda(b,p,c)$ as an integer interval).
    For each pair of vertices $(b,i)$ and $(c,i-1)$ with $b\subseteq c$, we add the edge $\left((b,i), \texttt{refines}, (c,i-1)\right)$.
    
    We now show that $U' = U_k(G)$ and, hence, that we have reconstructed $U_k(G)$ from $S_k(G)$.
    
    \begin{description}
        \item[$\mathbf{V(U') = V(U_k(G))}$.]
        By Definition~\ref{def:condensed_summary} and the definition of $U'$, $V(U')$ is the set of all pairs $(b,i)$ with $\mu(b)\leq i\leq\nu(b)$.
        But this is exactly the set of pairs $(b,i)$ where $b\in B_i(G)$, which is $V(U_k(G))$ by Definition~\ref{def:uncondensed_summary}.
        \item[$\mathbf{E(U')\subseteq E(U_k(G))}$.]
        Suppose that $e = ((b,i), p, (c,j))\in E(U')$.
        By the definition of~$U'$, $j=i-1$ and $\mu(b)\leq i\leq\nu(b)$.
        By the definition of $S_k(G)$, there is an edge $(s,p,o)\in G$ for some $s\in b$ and $o\in c$.
        Therefore, by Definition~\ref{def:uncondensed_summary}, $e\in E(U_k(G))$.
        
        \item[$\mathbf{E(U_k(G))\subseteq E(U')}$.]
        Suppose $e = ((b,i), p, (c,j)) \in E(U_k(G))$.
        Then, by Definition~\ref{def:uncondensed_summary},  $j=i-1$, $b\in B_i(G)$, $c\in B_{i-1}(G)$ and $G$~contains an edge $(s,p,o)\in G$ for some $s\in b$ and $o\in c$.
        Therefore, $S_k(G)$ contains an edge $(b, p, c)$ with label $[f, \ell]$ such that $f\leq i\leq \ell$.
        Therefore, $U'$ contains all edges $((b,t), p, (c,t-1))$ for $f\leq t\leq \ell$ so, in particular, $U'$ contains the edge~$e$.
        \qedhere
    \end{description}
\end{proof}

\begin{theorem}
    \label{thm:SG-upper-bound}
    For a graph $G$ with $n$ vertices and $k\geq 1$, the condensed summary $S_k(G)$ has at most $2n-1$ vertices and $(2n-2)(|\Sigma_E|+1)$ edges.
\end{theorem}
\begin{proof}
\label{proof:thm:SG-upper-bound}
    Let $B = \{V(G)\} \cup \bigcup_{i\geq 0} B_i(G)$.
    Every vertex in the summary $S_k(G)$ corresponds to a set $b \in B$, \ie $V(S_k(G))\subseteq B$, so it is enough to show that $|B|\leq 2n-1$.
    
    Consider the tree~$T$ whose vertices are the elements of~$B$, with the following edges:
    \begin{itemize}
        \item an edge from $b$ to $V(G)$ for each block $b\in B_0(G)$;
        \item an edge from $b$ to~$c$ if $b\subsetneq c$ and there is some~$i>0$ such that $b\in B_i(G)$ and $c\in B_{i-1}(G)$.
    \end{itemize}
    
    Note that, if $B_0(G) = \{V(G)\}$, the first edge described is a self-loop.
    The remaining edges are analogous to \texttt{refines} edges in condensed summaries.
    $T$'s~root is the set $V(G)$, and its leaves are the blocks of the full bisimulation relation on~$G$.
    Since these blocks partition $V(G)$, $T$~has at most $n$~leaves.
    If $B_0(G)\neq \{V(G)\}$ then $|B_0(G)|>1$, since $B_0(G)$ is a partition.
    Further, each $B_i(G)$ is a refinement of $B_{i-1}(G)$.
    Therefore, each non-leaf vertex of~$T$ has out-degree at least~$2$.
    The number of nodes in~$T$ is then bounded by the number of nodes in a binary tree with $n$~leaves, which is $2n-1$.
    
    $T$~is a tree on at most $2n-1$ vertices, so has at most $2n-2$ edges.
    Each edge in~$T$ corresponds to up to $(|\Sigma_E|+1)$ parallel edges in the summary graph: up to $|\Sigma_E|$ data edges from the bisimulation (step~\ref{def:condensed_edges} of Definition~\ref{def:condensed_summary}) plus the \texttt{refines} edge label (step~\ref{def:refines_edges}).
\end{proof}

In contrast to the condensed summary, the number of vertices in the uncondensed summary for $k$-bisimulation keeps growing as $k$~increases.
We note that, on an $n$-vertex graph, $n$-bisimulation corresponds to full bisimulation, so there is no point going beyond that number of iterations.
If we restrict to $n$-bisimulation on $n$-vertex graphs, there may be $\Theta(n^2)$ vertices in the uncondensed summary.
Consider a directed path $v_n, \dots, v_2, v_1$, with all vertices and edges having the same label.
In this graph, two vertices are $k$-bisimilar if they have an outgoing path of length at least~$k$.
Thus, the equivalence classes of the $k$-bisimulation relation are $\{v_n, \dots, v_{k+1} \}$, $\{v_k\}$, \dots, $\{v_2\}$, $\{v_1\}$.
Therefore, the $k$-bisimulation relation for the path has $k+1$ classes and $(n-1)$-bisimulation is full bisimulation.
Thus, the uncondensed summary of the path up to full bisimulation contains $1 + \dots + n = \Theta(n^2)$ vertices.

\newcommand{\dirtyBlockSet}{\textsl{dirtyBlockSet}}
\newcommand{\block}{\textsl{block}}
\newcommand{\newBlock}{\textsl{newBlock}}
\newcommand{\refinedBlockSet}{\textsl{refinedBlockSet}}
\newcommand{\signatureBlockMap}{\textsl{sigBlockMap}}
\newcommand{\edge}{\textsl{edge}}
\newcommand{\obj}{\textsl{obj}}
\newcommand{\sig}{\textsl{sig}}
\newcommand{\labelSlant}{\textsl{label}}
\newcommand{\mapping}{\textsl{mapping}}
\newcommand{\refinedBlock}{\textsl{refinedBlock}}
\newcommand{\subj}{\textsl{subj}}
\newcommand{\Mid}{\;\big\vert\;}

\newcommand{\negativeParIndent}{\hspace*{-5pt}}

\newcommand{\newRefinesMap}{\ensuremath{R}}
\newcommand{\previousRefinesMap}{\ensuremath{R'}}

\begin{algorithm}[h]
    \caption{Bisimulation computation by block-based iterative refinement.}
    \label{alg:refinement}
    \begin{algorithmic}[1]
    \Function{Bisimulation}{$G = (V,E,\ell_V,\Sigma_E)$, $\mathrm{useVertexLabels}$}
\\
        \InlineComment{Initialize first partition ($0$-bisimulation)}
        \If{$\mathrm{useVertexLabels = TRUE}$} \label{ln:start_initialization}
            \State $B \gets \textsc{PartitionByVertexLabel}(G)$ \Comment{Call to Alg.~\ref{alg:zero_initialization}}
        \Else
            \State $B \gets \{ (V,0) \}$ \Comment{One block, with all vertices}
        \EndIf
        \\
        \InlineComment{All initial blocks are dirty}
        \State $\dirtyBlockSet \gets B$\label{ln:create_dirty_block_set}
        \State $\newRefinesMap \gets \operatorname{new} \operatorname{HashMap}()$\label{ln:end_initialization} \Comment{Create refines edge map}
        \\
        \InlineComment{Compute $i$-bisimulation}
        \For{$i$ \texttt{in} $\mathbb{N}_{>0}$} \Comment{Exit condition at line~\ref{ln:exit_condition}}\label{ln:start_loop}
            \State $B'\gets B$\label{ln:update_M}
            \State $\previousRefinesMap \gets \newRefinesMap$\Comment{Store last refines edge map}
            \State $\newRefinesMap \gets \operatorname{new} \operatorname{HashMap}()$\Comment{Clear refines edge map}\label{ln:make_split_block_set}
            \For{($\block$, $j$) \texttt{in} $\dirtyBlockSet$} \Comment{Only check dirty}\label{ln:start_refinement}
                \State $\signatureBlockMap \gets \operatorname{new} \operatorname{HashMap}()$\label{ln:start_compute_signature}
                \For{$v$ \texttt{in} $\block$}
                    \State $\textsl{outE} \gets G.\operatorname{outEdges}(v)$
                    \State $\sig \gets \{(p, B'.\operatorname{blockOf}(o)) \mid (v,p,o) \in \textsl{outE}\} $ \label{ln:compute_signature}
                    \State $\signatureBlockMap.\operatorname{addToBlock}(\sig,v)$\label{ln:end_compute_signature}
                \EndFor
                \If{$|\signatureBlockMap| > 1$}\label{ln:multiple_signatures}
                    \State $B.\operatorname{remove}((\block,j))$ \Comment{Remove old block}\label{ln:erase_dirty}
                    \For{$\newBlock$ \texttt{in} $\signatureBlockMap.\operatorname{values}()$} \label{ln:loop_signatures}
                        \State $B.\operatorname{add}((\newBlock,i))$\Comment{Add to partition}\label{ln:addNewBlock}\label{ln:add_dirty_to_split}
                        \State $\newRefinesMap.\operatorname{add}((\newBlock, (\block, j)))$\label{ln:end_refinement}
                    \EndFor
                \EndIf
                \State $\textsc{EmitDataEdges}((\block, j), i, \signatureBlockMap, \previousRefinesMap)$\label{ln:emit_data_edges}
            \EndFor
            
            \If{$\newRefinesMap.\operatorname{keys}() = \emptyset$} \Comment{Terminate at the fixed point} \label{ln:exit_condition}
                \State \Break \EndIf\label{ln:exit}
            \State $\dirtyBlockSet \gets \emptyset$\label{ln:make_dirty_block_set}
            \For{$\refinedBlock$ \texttt{in} $\newRefinesMap.\operatorname{keys}()$} \Comment{Mark dirty blocks}\label{ln:start_mark_dirty}
                \For{$v$ \texttt{in} $\refinedBlock$}\label{ln:iterate_over_v_in_split}
                    \For{$(s,p,v)$ \texttt{in} $G.\operatorname{inEdges}(v)$}\label{ln:get_incomming}
                        \State $(\block,j) \gets B'.\operatorname{blockOf}(s)$\label{ln:get_subject_index}
                        \State $\dirtyBlockSet \gets \dirtyBlockSet \cup \{(\block,j)\}$
                    \EndFor
                \EndFor
            \EndFor \label{ln:end_mark_dirty}
            \State \textbf{output} $\newRefinesMap$  \Comment{Persist $\newRefinesMap$}\label{ln:emit_R}
        \EndFor
        \State $\textsc{EmitFinalDataEdges}(B,\newRefinesMap)$\label{ln:emit_final_data_edges}
    \EndFunction
    \end{algorithmic}
\end{algorithm}

\begin{algorithm}[h]
    \caption{Split on vertex labels to compute the $0$-bisimulation.}
    \label{alg:zero_initialization}
    \begin{algorithmic}[1]
    \Function{PartitionByVertexLabel}{$G = (V,E,\ell_V,\Sigma_E)$}
        \State $\textsl{sigBlockMap} \gets \operatorname{new} \operatorname{HashMap}()$ \Comment{Label sets to blocks}
        \For{$v\in V$} 
            \State $\textsl{sigBlockMap}.\operatorname{addToBlock}(\ell_V(v), (v, 0))$
        \EndFor
        \State \Return $\textsl{sigBlockMap}.\operatorname{values}()$
        \EndFunction
    \end{algorithmic}
\end{algorithm}

\begin{algorithm}[h]
    \caption{Find and output data edges to add to the summary}
    \label{alg:data_edges}
    \begin{algorithmic}[1]
    \Function{EmitDataEdges}{$(\block, j), i, \signatureBlockMap, \newRefinesMap$}
    \State $\textsl{sigPairs} \gets \bigcup \signatureBlockMap.\operatorname{keys}()$
    \State $\textsl{parts} \gets \{ (p, \newRefinesMap(b)) \Mid (p, (b, l)) \in \textsl{sigPairs} \land b \in \newRefinesMap.\operatorname{keys}() \}$
    \\
    \InlineComment{If the source block refines, all the outgoing edges are emitted}
    \If{$|\signatureBlockMap| > 1$}
        \State $\textsl{parts} \gets \textsl{parts} \cup \{ (p, (b, l)) \in \textsl{sigPairs} \Mid  b \notin \newRefinesMap.\operatorname{keys}()\}$
    \EndIf
    
    \For{$(p, (\textsl{targetBlock}, m))$ \texttt{in} $\textsl{parts}$}
        \State $\textsl{dataEdge} \gets (\block, p, \textsl{targetBlock})$\\
        \InlineComment{Start when source and target first appear, end at last step}
        \State $\textsl{interval} \gets [\operatorname{max}(j,l+1), i-1]$ \Comment{$[f, \ell]$ in Def.~\ref{def:condensed_summary}}
        \State \textbf{output} $(\textsl{dataEdge}, \textsl{interval})$ \Comment{Persist the edge}
    \EndFor
    \EndFunction
    \end{algorithmic}
\end{algorithm}

\begin{algorithm}[h]
    \caption{Find and output the data edges at the fixed point}
    \label{alg:final_data_edges}
    \begin{algorithmic}[1]
    \Function{EmitFinalDataEdges}{$B$, $G$}
        \For{($\block$, $j$) \texttt{in} $B$}
            \State $\textsl{dataEdges} \gets \emptyset$
            \For{$v$ \texttt{in} $\block$}
                \For {$(v,p,o) \in G.\operatorname{outEdges}(v)$}
                     \State $(\textsl{targetBlock}, m) \gets B.\operatorname{blockOf}(o)$
                     \State $\textsl{dataEdge} \gets (\block, p, \textsl{targetBlock})$
                     \State $\textsl{interval} \gets [\operatorname{max}(j,m+1), \infty]$ \Comment{Compute $[f, \ell]$}
                     \State $\textsl{dataEdges} \gets \textsl{dataEdges} \cup \textsl{dataEdge}$                 
                \EndFor
            \EndFor
        \State \textbf{output} \textsl{dataEdges} \Comment{Persist the edges}
        \EndFor
    \EndFunction
    \end{algorithmic}
\end{algorithm}

\section{Algorithm for Multilevel Bisimulation}
\label{sec:algorithm}

We present Algorithm~\ref{alg:refinement}, our algorithm for computing condensed summaries~$S_k$ of the semantic graphs described in Definition~\ref{defn:semantic-graph}.
The algorithm initially partitions vertices by their label, producing $B_0$ as in Definition~\ref{def:edge-labelled-fw-bisimulation}.
For $i\geq 0$, having constructed~$B_i$, we construct $B_{i+1}$ by examining the outgoing edges from the vertices in each block $b\in B_i$.
For each vertex, we compute a ``signature'', which is the set of pairs $(p,c)$ where $p\in\Sigma_E$ is an edge label and $c$~is a block in~$B_i$.
If all of $b$'s vertices have the same signature, then $b$~is retained in~$B_{i+1}$.
Otherwise, $b$ is refined (split) into one block per signature, in $B_{i+1}$, thus implementing the inductive step of Definition~\ref{def:edge-labelled-fw-bisimulation}.
At each level, \texttt{refines} edges are outputted, as well as any terminated data edges and their intervals. At the fixed point, any remaining data edges are outputted.

To scale to large graphs, we apply the following optimization.
Consider a block $b\in B_i$ for some $i>0$.
Suppose we compute the signatures of $b$'s vertices, and each vertex sends an edge labelled~$p$ to a vertex in some block~$c\in B_i$.
If $c$~is refined into blocks $c_1$ and~$c_2$ in~$B_{i+1}$ then, in~$B_{i+2}$, $b$~might refine into a block of vertices adjacent to~$c_1$ and a block adjacent to~$c_2$.
However, if $b$ does not have outgoing edges to any block that is refined in~$B_{i+1}$, then $b$~cannot refine in~$B_{i+2}$, because all its vertices will still have the same signature.
More generally, a block can only be refined at the current level if it has neighbouring vertices in a block refined at the previous level.
If a block~$b$ has neighbours in a block that was refined at the previous level, we say that $b$~is \emph{dirty}, and we only consider dirty blocks for refinement.
Singleton blocks (containing only one vertex) cannot refine, but are still marked in order to emit data edges.

The algorithm has three sections.
The first is \emph{initialization} (lines~\ref{ln:start_initialization}--\ref{ln:end_initialization}). 
The second 
is the computation of the bisimulation by \emph{refinement} with \emph{bookkeeping} of the dirty block set.
Refinement (lines~\ref{ln:start_loop}--\ref{ln:exit} and \ref{ln:emit_R}--\ref{ln:emit_final_data_edges}) iterates over levels and refines blocks until a fixed point is reached, described in Section~\ref{sec:algo:refinement}.
The third part is the bookkeeping of the dirty block set at lines~\ref{ln:make_dirty_block_set}--\ref{ln:end_mark_dirty}, described in Section~\ref{subsec:dirty_blocks}. 

There are two ways to initialize the Algorithm~\ref{alg:refinement}, i.\,e., compute the $0$-bisimulation.
We may choose to initially class all vertices as equivalent, or we may initially partition by vertex label~$\ell_v$, as per Definition~\ref{def:edge-labelled-fw-bisimulation}.
The latter case is handled by calling Algorithm~\ref{alg:zero_initialization}.

\subsection{Refinement}
\label{sec:algo:refinement}

The refinement part of Algorithm~\ref{alg:refinement} (lines~\ref{ln:start_loop}--\ref{ln:exit} and \ref{ln:emit_R}--\ref{ln:emit_final_data_edges}) corresponds to the inductive step in Definition~\ref{def:edge-labelled-fw-bisimulation}.
In the algorithm, $B$~is always the current partition of~$V$, while $B'$~is the partition of the previous bisimulation level. 
The algorithm iterates until no blocks are refined (line~\ref{ln:exit_condition}), \ie until $B=B'$ and no further refinement is possible, as discussed in Section~\ref{sec:prelim:bisimulation}.

Each iteration proceeds by checking every dirty block, $\block$, of the previous partition~$B'$ and refining them if necessary (lines \ref{ln:start_refinement}--\ref{ln:end_refinement}).
For now, the reader may assume that every block in~$B'$ is dirty; 
we explain in the next section how we mark blocks as dirty, such that only dirty blocks can be refined at the next iteration.

To check whether $\block$ needs to be refined, we compute the signature of each vertex within it (lines \ref{ln:start_compute_signature}--\ref{ln:end_compute_signature}).
The signature of a vertex~$v$ is the set of all pairs $(p,(c,j))$ where $c$~is a block of~$B'$ and $j$ is its \emph{first} level, and where the input graph~$G$ contains an edge $(v,p,o)$ with $o\in c$.
This is computed at line~\ref{ln:compute_signature}.
Signatures are tracked in the hash map $\signatureBlockMap$.
The keys of this map are signatures, and the value associated with signature $\sig$ is the set of vertices in $\block$ that have this signature.
The operation $\operatorname{addToBlock}(\sig,v)$ (line~\ref{ln:end_compute_signature}) first looks up the set of vertices associated with key $\sig$.
If such a set is stored in the map, $v$~is added to it; otherwise, the association between key $\sig$ and the set $\{v\}$ is added to the map.

When we reach line~\ref{ln:multiple_signatures}, all signatures have been computed.
If more than one signature was found within $\block$, then $\block$ must be refined into two or more new blocks (lines \ref{ln:multiple_signatures}--\ref{ln:end_refinement}).
We remove the block from~$B$ (line~\ref{ln:erase_dirty}).
Then, for each signature we found within $\block$, we add the set of vertices with that signature to~$B$ as a new block (line~\ref{ln:add_dirty_to_split}). For each new block, we store the associated \texttt{refines} edge in $R$ (line~\ref{ln:end_refinement}). These will be emitted later (line~\ref{ln:emit_R}).
At line~\ref{ln:emit_data_edges}, we call Algorithm~\ref{alg:data_edges} on $\block$ to emit terminated data edges. If $\block$ refines, all outgoing data edges are emitted; otherwise only the data edges to previously refined blocks (at $i-1$) are emitted. These two cases together cover all outgoing and incoming data edges from splitting blocks, \ie terminated data edges.

Finally at line~\ref{ln:emit_final_data_edges}, once the fixed point has been found, Algorithm~\ref{alg:final_data_edges} is called to emit any remaining data edges.

We note that, in our implementation, blocks are accessed via integer identifiers.
The $\operatorname{blockOf}$ method used to retrieve the (identifier of) the block containing a vertex, along with the bisimulation iteration at which it was created, is implemented by a reverse index.

\subsection{Dirty Block Management}
\label{subsec:dirty_blocks}
As described above, and with a technique inspired by \citep{Paige_Three}, we only consider refining blocks that might split in the current iteration.
This excludes blocks that have outgoing edges only to blocks that were not refined in the previous iteration.

All other blocks are marked as \emph{dirty}, which means they need to be checked for refinement. Note that singletons, \ie blocks containing one vertex, cannot refine, but are still marked for Algorithm~\ref{alg:data_edges}.

Below, we formally define dirty blocks and then provide an example.
Finally, we describe the bookkeeping in our algorithm for managing the dirty blocks.

\subsubsection{Dirty Block Definition}
To define what blocks are dirty, we first prove that blocks meeting specific conditions will not refine (Theorem~\ref{thm:clean_blocks}).
    \begin{remark}[Non-refinement]
    \label{rem:nonrefinement}
    As a consequence of Definition~\ref{def:edge-labelled-fw-bisimulation}, we say a block $b \in B_i^\mathrm{fw}$ does not refine at level $i$ if $b \in B_{i-1}^\mathrm{fw}$.
\end{remark}
\begin{theorem}
    \label{thm:clean_blocks}
    A block $c \in B_{i-1}^\mathrm{fw}$, with $i \geq 2$, will not refine at $i$ if:\\
    for every edge $(v,p,v') \in E$, with $v \in c$, $v'$ is in a block that does not refine at $i-1$.
\end{theorem}
\begin{proof}
    Let $u$ and $v$ be any two vertices in the same block $c \in B_{i-1}^\mathrm{fw}$ and let $i \geq 2$.
    Since $u$ and $v$ share the same block at level $i-1$, by Definition~\ref{def:edge-labelled-fw-bisimulation} these vertices will be in the same block $b \in B_i^\mathrm{fw}$ if and only if:
    \begin{itemize}
        \item \textbf{(Second inductive condition)} for every edge $(u, p, u') \in E$ there exists an edge $(v, p, v') \in E$ with $u'$ and~$v'$ in the same block $c'\in B_{i-1}^\mathrm{fw}$, and vice versa.
    \end{itemize}
    Since $i \geq 2$, $u$ and $v$ are in the same block $c$ because of the inductive case in Definition~\ref{def:edge-labelled-fw-bisimulation} and thus the second inductive condition holds for $u$ and $v$ at $i-1$. Let $u'$ and $v'$ be any two vertices such that $(u, p, u') \in E$ and $(v, p, v') \in E$. If every $u'$ and $v'$ is in a block that does not refine at $i-1$, then by definition, any pair of $u'$ and $v'$ that is in the same block at level $i-2$ will also be in the same block at level $i-1$. This satisfies the second inductive condition for $u$ and $v$ at level $i$. This means that every vertex in $c$ will be in $b$, \ie $c \subseteq b$.
    Since bisimulation is a refinement process, we also get $b \subseteq c$. This means $b=c$, so $c$ indeed does not refine at level~$i$.
\end{proof}

Theorem~\ref{thm:clean_blocks} shows that a block will not refine if none of the vertices contained in it has an outgoing edge to a block that was refined in the previous level. Any block that fails this condition might still refine. We call these 
\textit{dirty blocks}.

\begin{definition}[Dirty Block]
    \label{def:dirty_block}
    A block $c \in B_{i-1}^\mathrm{fw}$ is \emph{dirty} if there
    is an edge $(v,p,v') \in E$, with $v \in c$, and $v'$ is in a block that refines at $i-1$, \ie the condition for Theorem~\ref{thm:clean_blocks} fails.
\end{definition}

\subsubsection{Dirty Block Example}
\label{subsec:dirty_blocks_example}

Figure~\ref{fig:summary_example} provides an example of how dirty blocks can speed up our algorithm.
At the first level ($i=0$) all vertices are clustered together, because the original graph has no vertex labels. This initial block is marked as dirty. After performing one refinement step (see Algorithm~\ref{alg:refinement}) we get to the partition at $i=1$. All blocks, except $\{0\}$ are marked dirty, as they have data edges pointing to a splitting block. After another refinement step it turns out that only block $\{1,2,3\}$ has refined, resulting in blocks $\{1\}$ and $\{2,3\}$. Both are marked dirty. Since $\{1\}$ is a singleton it cannot refine however, it is still marked for the purposes of emitting data edges via Algorithm~\ref{alg:data_edges}. Now, only $\{2,3\}$ has to be checked for refinement. At $i=3$ it has refined into two singletons. Since there are only dirty singletons, we can conclude early that the fixed point has been reached; however, we still perform one more refinement step to emit data edges. In the end, only \emph{five} blocks had to be checked for refinement (\emph{\textcolor{mypink}{Dirty}} + \emph{\textcolor{mypink}{Spliting}}), whereas a naive algorithm would have had to check \emph{sixteen} (all blocks up to and including $i=3$).

\begin{table}[t]
    \centering
    \caption{Statistics of the datasets \textit{after} preprocessing. Vertex types are identified by their set of outgoing \texttt{rdf:type} edges.}
    \label{tab:datasets}
    \resizebox{\linewidth}{!}{  
        \begin{tabular}{|l|r|r|r|r|}
            \hline
            & \multicolumn{2}{c|}{\textbf{Vertex}} & \multicolumn{2}{c|}{\textbf{Edge}} \\
            \hline
            \textbf{Data Graph} & \textbf{Count} & \textbf{Types} & \textbf{Count} & \textbf{Types} \\
            \hline
            \textbf{Domain Specific} \\
            \hline
            DBnary-42M & 9.8M & 33 & 42M & 37 \\
            \hline
            DBpedia-850M & 129M & 2,294,861 & 868M & 54,807 \\
            \hline
            SemOpenAlex-23B & 2,504M & 1 & 23,151M & 116 \\
            \hline
            \textbf{Web crawl} \\
            \hline
            BTC2014-350M & 80M & 1,757,308 & 352M & 1,419,618 \\
            \hline
            Laundromat-28B & 3,792M & 2,883,105 & 28,362M & 1,168,916 \\
            \hline
            Laundromat-NL-28B & 3,788M & 2,883,099 & 28,340M & 1,168,908 \\
            \hline
            \textbf{Synthetic} \\
            \hline
            LUBM-13M & 2M & 16 & 13M & 18 \\
            \hline
            BSBM-100M & 15M & 1,288 & 99M & 40 \\
            \hline
            BSBM-1B & 155M & 6,152 & 1,039M & 40 \\
            \hline
        \end{tabular}
    }
\end{table}

\subsubsection{Bookkeeping for Dirty Blocks}
\label{sec:bookkkeping}
Now that we have formally defined the dirty blocks, we can review Algorithm~\ref{alg:refinement} and analyze the relevant bookkeeping. 
Line~\ref{ln:create_dirty_block_set} initializes the dirty block set by marking all non-singleton blocks as dirty.
We use the keys in map \textsl{R} to track the blocks that are refined at the current level.
At the start of each iteration, the map is reset at line~\ref{ln:make_split_block_set}, and refines edges (as described in Section~\ref{sec:algo:refinement}) are added to the map at line~\ref{ln:end_refinement}.

At lines~\ref{ln:start_mark_dirty}~to~\ref{ln:end_mark_dirty}, we consider in turn each block that was refined at the current bisimulation level.
We examine all incoming edges to the current block (line~\ref{ln:iterate_over_v_in_split} and line~\ref{ln:get_incomming}).
We mark the blocks of the source vertices of these edges as dirty (line~\ref{ln:end_mark_dirty}).
As described above, only dirty blocks can be refined at the next iteration.

\subsubsection{The Unoptimized Algorithm}
Replace lines \ref{ln:make_dirty_block_set}--\ref{ln:end_mark_dirty} (the bookkeeping of the dirty block optimization) with the line:
\begin{algorithmic}[1]
\State $\dirtyBlockSet \gets B$
\end{algorithmic}

\subsection{Algorithm Running Time}

Algorithm~\ref{alg:refinement} can be shown to run in time $O(mn)$, when the input is a graph~$G$ with $n$~vertices and $m$~edges.
We focus on the bisimulation loop (lines~\ref{ln:start_loop}--\ref{ln:emit_R}), which reaches full bisimulation in $\leq n$ iterations.
The key point is that the loop at lines~\ref{ln:start_compute_signature}--\ref{ln:end_compute_signature} iterates through the $\leq m$ outgoing edges from dirty blocks.
Considering the case where $V(G)=\{1,\dots,n\}$ and $E(G)=\{(u,v)\mid u<v\}$, this can be $\Theta(m)$ edges.
Using hash maps to store sets and using integer IDs for blocks allows each of the necessary operations on blocks to be performed in time~$O(1)$.

\begin{table*}[t]
    \centering
    \caption{Summary graph statistics.
    ``Depth'' is the depth at which full bisimulation is reached. We then report the number of vertices and edges in the summary graph (with percentage differences from the input graph in parentheses), the number of singleton blocks in the condensed bisimulation, and the number of data edges (\ie summary graph edges excluding \texttt{refines} edges). We omit the number of \texttt{refines} edges as it is always equal to the number of vertices minus the number of equivalence classes in the $0$-bisimulation. Finally, we report how many times the condensed representation is smaller than an equivalent uncondensed representation, in terms of vertices (V) and data edges (Data).}    \resizebox{1.0\textwidth}{!}{  
        \begin{tabular}{|l|r|r|r|r|r|r|}
            \hline
            \textbf{Summary Graph} & \textbf{Depth} & \textbf{ Blocks (Vertices)} & \textbf{ Edges} & \textbf{ Singletons} & \textbf{ Data} & \textbf{ Condensation Factor} \\
            \hline
            \textbf{Domain Specific} \\
            \hline
            DBnary-42M & 15 & 510,936 \color{pos}\textbf{(-95\%)} & 3,796,707 \color{pos}\textbf{(-91\%)} & 338,853 & 3,285,804 & 10.92 (V), \phantom{000}9.78 (Data)\\
            \hline
            DBpedia-850M & 40 & 27,531,036 \color{pos}\textbf{(-79\%)} & 829,666,106 \color{pos}\textbf{(\phantom{0}-4\%)} & 21,212,128 & 802,135,071 & 35.75 (V), \phantom{00}19.36 (Data)\\
            \hline
            SemOpenAlex-23B & 18 & 216,134,253 \color{pos}\textbf{(-91\%)} & 15,852,564,686 \color{pos}\textbf{(-32\%)} & 191,266,027 & 15,636,430,434 & 16.91 (V), \phantom{00}12.02 (Data) \\
            \hline
            \textbf{Web crawl} \\
            \hline
            BTC2014-350M & 148 & 8,128,410 \color{pos}\textbf{(-90\%}) & 109,519,012 \color{pos}\textbf{(-69\%)} & 5,885,340 & 103,147,910 & 133.51 (V), \phantom{00}80.37 (Data)\\
            \hline
            Laundromat-28B & 4,757 & 184,801,918 \color{pos}\textbf{(-95\%)} & 6,057,563,784 \color{pos}\textbf{(-79\%)} & 141,270,774 & 5,872,761,867 & 4400.04 (V), 3011.22 (Data)\\
            \hline
            Laundromat-NL-28B & 1,268 & 182,694,487 \color{pos}\textbf{(-95\%)} & 6,049,220,472 \color{pos}\textbf{(-79\%)} & 140,296,641 & 5,866,525,986 & 1177.15 (V), \phantom{0}802.99 (Data)\\
            \hline
            \textbf{Synthetic} \\
            \hline
            LUBM-13M & 4 & 54,807 \color{pos}\textbf{(-97\%)} & 382,918 \color{pos}\textbf{(-97\%)} & 31,084 & 328,127 & 1.15 (V), \phantom{000}1.87 (Data) \\
            \hline
            BSBM-100M & 4 & 437,659 \color{pos}\textbf{(-97\%)} & 5,190,555 \color{pos}\textbf{(-95\%)} & 99,711 & 4,754,184 & 3.91 (V), \phantom{000}4.79 (Data)\\
            \hline
            BSBM-1B & 4 & 2,582,868 \color{pos}\textbf{(-98\%)} & 30,319,301 \color{pos}(\textbf{-97\%}) & 397,020 & 27,742,585 & 3.93 (V), \phantom{000}4.83 (Data)\\
            \hline
        \end{tabular}
    }
    \label{tab:summary_graph_stats}
\end{table*}

\section{Experiments}
\label{sec:experimental_apparatus}

Experiments\footnote{Exact code (tag: condensed-summaries-paper-CIKM) available at: \url{https://github.com/R-van-Bakel/Multi-Summaries/tree/dfd998528661f102507f7c2e807a056f7df50933}} are performed on the LUMI HPC cluster.
For SemOpen\-Alex and both versions of the Laundromat we used machines with \texttt{2$\times$ AMD EPYC 7742} CPUs, \texttt{2$\times$64} cores and \texttt{2/4 TiB} of memory. For all other datasets we used machines with \texttt{2$\times$ AMD EPYC 7763} CPUs, \texttt{2$\times$64} cores and \texttt{256/512/1024 GiB} of memory.

\subsection{Datasets}

We test our algorithm on several graphs to get an indication of its performance in practice. There are three types of graph: \emph{domain specific graphs} (DBnary~\cite{DBLP:conf/lrec/Serasset12}, DBpedia~\cite{DBLP:conf/semweb/AuerBKLCI07} and SemOpenAlex~\cite{DBLP:conf/semweb/FarberLKAH23}), \emph{web crawls} (BTC2014~\cite{DBLP:conf/semweb/HerreraHK19}, Laundromat~\cite{DBLP:conf/semweb/BeekRBWS14}) and \emph{synthetic graphs} (LUBM~\cite{DBLP:journals/ws/GuoPH05}, BSBM~\cite{DBLP:journals/ijswis/BizerS09}). 
Descriptive statistics of the datasets after applying preprocessing can be found in Table~\ref{tab:datasets}.

\textbf{DBnary} \cite{DBLP:conf/lrec/Serasset12}
represents data from Wiktionary, a multilingual dictionary. Because of its simple schema, it is likely very compressible.
\textbf{DBpedia} \cite{DBLP:conf/semweb/AuerBKLCI07}
has data from various \emph{Wikimedia} projects. It covers many domains, has a large schema, and is likely less compressible.
\textbf{SemOpenAlex} \cite{DBLP:conf/semweb/FarberLKAH23}
contains publications, authors and institutions. It has a simple structure and is likely fairly compressible. 
\textbf{BTC2014} \cite{DBLP:conf/semweb/HerreraHK19}
BTC2014-350M is a part of the BTC2014 web crawl graph, which is crawled from millions of documents across hundreds of domains. 
It is likely to result in a large summary.
\textbf{Laundromat} \cite{DBLP:conf/semweb/BeekRBWS14}
contains public linked open data crawled by the laundromat service. 
It comes from many different sources, and we use it to test the scalability of our method.
\textbf{Laundromat-NL} (no lists) is a version with RDF lists removed.
\textbf{LUBM}~\cite{DBLP:journals/ws/GuoPH05} describes people working at 100 universities. It is synthetic and has a repetitive structure, and is hence very compressible.
\textbf{BSBM-100M} and \textbf{BSBM-1B} \cite{DBLP:journals/ijswis/BizerS09}
contain the synthetic dataset from the \emph{B}erlin \emph{S}PARQL \emph{B}ench\emph{m}ark, representing an e-commerce use case, with vendors, products, consumers, and reviews. 
We use two versions of different sizes, making it possible to compare their summaries.
The repetitiveness should make it very compressible.

All datasets have labelled edges. 
We chose reasonably large datasets that cover a range of graph types, with a correspondingly wide range of topologies.
The graphs have at least a million vertices and tens of millions of edges,
spanning several orders of magnitude, going up to almost four billion vertices and almost thirty billion edges for the Laundromat dataset. 
The synthetic graphs, from relatively predictable generators, are very homogeneous, while the web crawls, having been crawled and merged from many different graphs, are much less so. 
We expect the domain-specific graphs to be more homogeneous than the web crawls, but less than the synthetic graphs. This choice of datasets thus allows us to analyze the behaviour of condensed summaries for graphs of different sizes and different levels of homogeneity. 

In preprocessing, we replace all literals, \ie vertices representing data rather than entities, with a single vertex. 
Literals have no outgoing edges, so all literals would appear in the same bisimulation block anyway; merging them in the input graph saves memory.

\begin{table}[t]
    \centering
    \caption{Time and memory consumption of Algorithm~\ref{alg:refinement}.
    }
        \begin{tabular}{|l|r|r|}
            \hline
            \textbf{Summary Graph} & \textbf{Time (min.)} & \textbf{Memory (GiB)} \\
            \hline
            \textbf{Domain Specific} \\
            \hline
            DBnary-42M & 0.22 & 2.70 \\
            \hline
            DBpedia-850M & 11.34 & 46.12 \\
            \hline
            SemOpenAlex-23B & 557.03 & 1042.34 \\
            \hline
            \textbf{Web crawl} \\
            \hline
            BTC2014-350M & 2.51 & 23.24 \\
            \hline
            Laundromat-28B & 550.94 & 1370.34 \\
            \hline
            Laundromat-NL-28B & 314.45 & 1397.48 \\
            \hline
            \textbf{Synthetic} \\
            \hline
            LUBM-13M & 0.06 & 0.71 \\
            \hline
            BSBM-100M & 0.30 & 4.64 \\
            \hline
            BSBM-1B & 3.85 & 50.27 \\
            \hline
        \end{tabular}
    \label{tab:instrumentation}
\end{table}

\begin{table}[t]
    \centering
    \caption{Time and memory consumption of Algorithm~\ref{alg:refinement} without dirty block optimization. Timeout happens after 24h.}
    \label{tab:instrumentation_no_dirty}
    \resizebox{1.0\columnwidth}{!}{
        \begin{tabular}{|l|r|r|}
            \hline
            \textbf{Summary Graph} & \textbf{Time (Min.)} & \textbf{Memory (GiB)} \\
            \hline
            \textbf{Domain Specific} \\
            \hline
            DBnary-42M & 0.68 \color{neg}\textbf{(\phantom{0}+209\%)} & 2.38 \color{pos}\textbf{(-12\%)} \\
            \hline
            DBpedia-850M & 34.83 \color{neg}\textbf{(\phantom{0}+207\%)} & 35.64 \color{pos}\textbf{(-23\%)} \\
            \hline
            SemOpenAlex-23B & 1276.65 \color{neg}\textbf{(\phantom{0}+129\%)} & 924.15 \color{pos}\textbf{(-11\%)} \\
            \hline
            \textbf{Web crawl} \\
            \hline
            BTC2014-350M & 50.19 \color{neg}\textbf{(+1900\%)} & 20.41 \color{pos}\textbf{(-12\%)} \\
            \hline
            Laundromat-28B & Timed out at $i=46$ & 1295.37 \color{pos}\textbf{(\phantom{0}-5\%)} \\
            \hline
            Laundromat-NL-28B & Timed out at $i=48$ & 1237.83 \color{pos}\textbf{(-11\%)} \\
            \hline
            \textbf{Synthetic} \\
            \hline
            LUBM-13M & 0.07 \color{neg}\textbf{(\phantom{00}+17\%)} & 0.62 \color{pos}\textbf{(-13\%)} \\
            \hline
            BSBM-100M & 0.52 \color{neg}\textbf{(\phantom{00}+73\%)} & 4.17 \color{pos}\textbf{(-10\%)} \\
            \hline
            BSBM-1B & 7.12 \color{neg}\textbf{(\phantom{00}+85\%)} & 43 \color{pos}\textbf{(-15\%)} \\
            \hline
        \end{tabular}
    }
\end{table}

\subsection{Results}
\label{sec:results}

In Table~\ref{tab:summary_graph_stats}, we report statistics on the summary graphs created for our datasets. 
Every summary graph has fewer vertices and edges than the original input graph. This is especially notable for the synthetic datasets, which all exhibit a reduction of at least $97\%$ in vertices and at least $95\%$ in edges.
Another notable pattern is that synthetic graphs reach full bisimulation in the fewest iterations (four), with domain-specific graphs requiring some more (dozens) and web crawls requiring the most iterations (hundreds or thousands).
When comparing the synthetic datasets BSBM-100M and BSBM-1B, we see first that both graphs reach full bisimulation at the same depth, despite BSBM-1B being tens of times larger. We also see that BSBM-1B compresses slightly further than BSBM-100M.
We observe that removing the RDF lists from the Laundromat dataset decreases the depth of full bisimulation considerably (from $4,757$ to $1,286$), while all other statistics remain more or less unchanged.

The last column of Table~\ref{tab:summary_graph_stats} also shows some interesting patterns. Expectedly, the condensation factor clearly correlates with the bisimulation depth. However, a less obvious result is that the condensation factor is always smaller for the data edges, except for the synthetic datasets.

Table~\ref{tab:instrumentation} shows that all datasets, even those with tens of billions of edges, can be processed in under ten hours, with most only taking seconds to minutes.
The memory footprint can still be substantial, reaching well over 1 TiB for the SemOpenAlex and Laundromat datasets. However, all other datasets fit in $64\, $GiB of memory, which commodity hardware can offer.
Table~\ref{tab:instrumentation_no_dirty} shows how the unoptimized algorithm performs compared to the standard algorithm.

\begin{figure*}[!t]
    \begin{subfigure}{.32\textwidth}
        \centering
        \includegraphics[height=3.6cm]{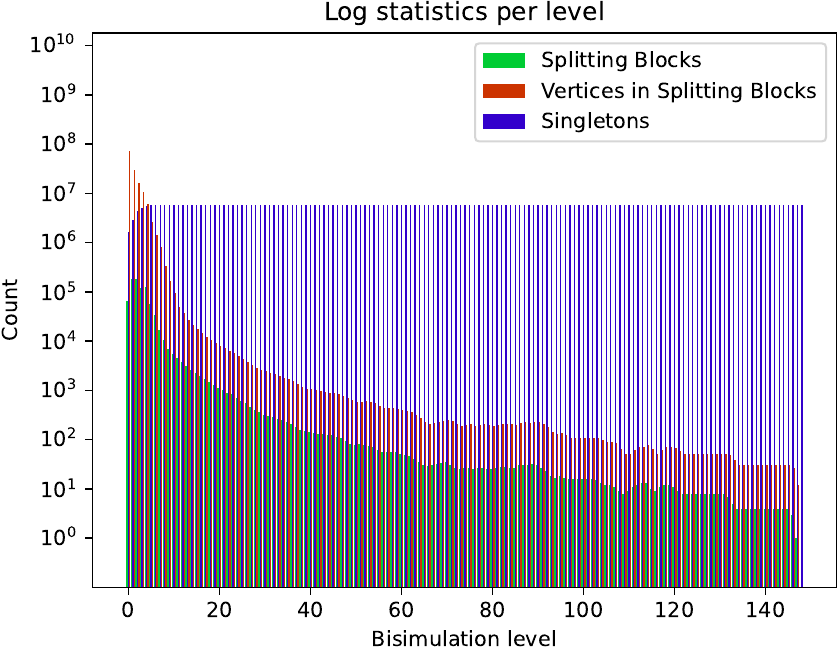}
        \caption{\textbf{Statistics BTC2014}}
        \label{fig:bars_BTC2014}
        \vspace{0.2cm}
    \end{subfigure}
    \begin{subfigure}{.32\textwidth}
        \centering
        \includegraphics[height=4.0cm]{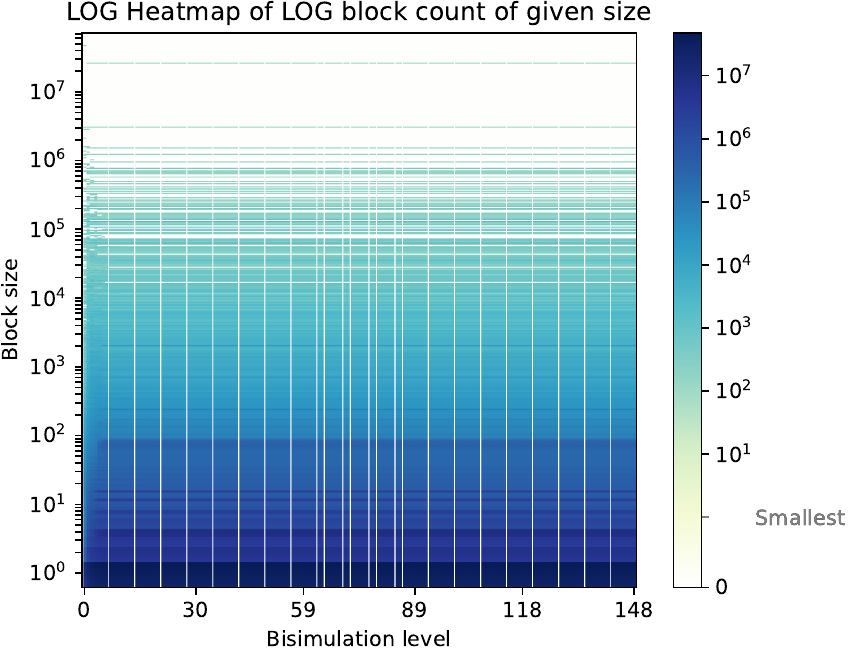}
        \caption{\textbf{Block Sizes BTC2014}}
        \label{fig:heatmap_2014}
        \vspace{0.2cm}
    \end{subfigure}
    \begin{subfigure}{.32\textwidth}
        \centering
        \includegraphics[height=4.0cm]{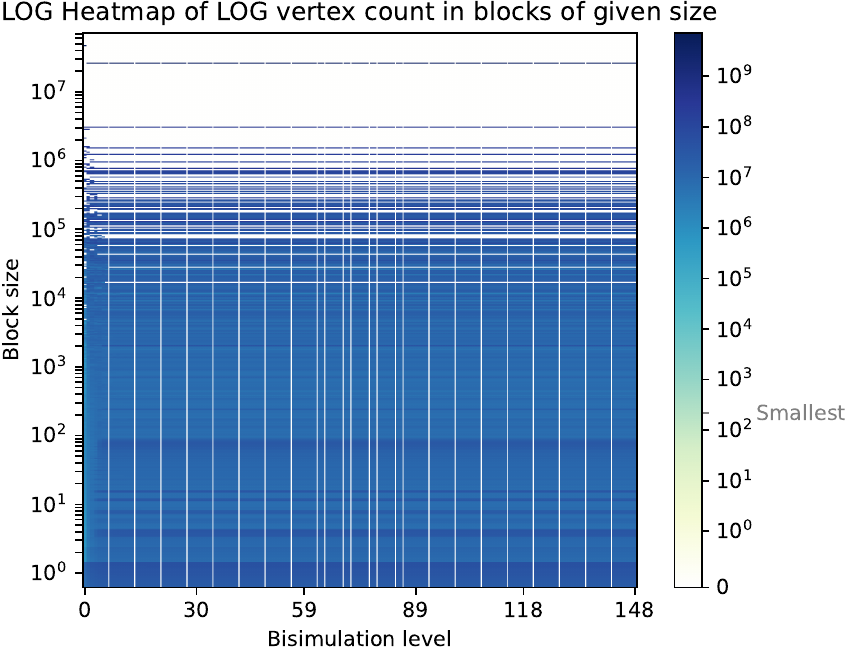}
        \caption{\textbf{Vertex Distribution\@ BTC2014}}
        \label{fig:heatmap_vertex_2014}
        \vspace{0.2cm}
    \end{subfigure}
    \begin{subfigure}{.32\textwidth}
        \centering
        \includegraphics[height=3.5cm]{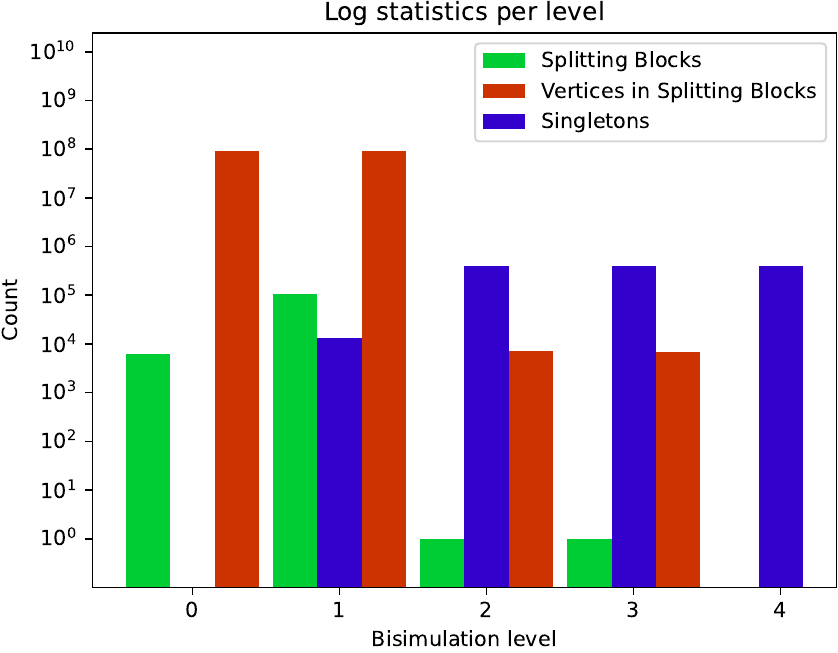}
        \caption{\textbf{Statistics BSBM-1B}}
        \label{fig:bars_BSBM1B}
    \end{subfigure}
    \begin{subfigure}{.32\textwidth}
        \centering
        \includegraphics[height=4.0cm]{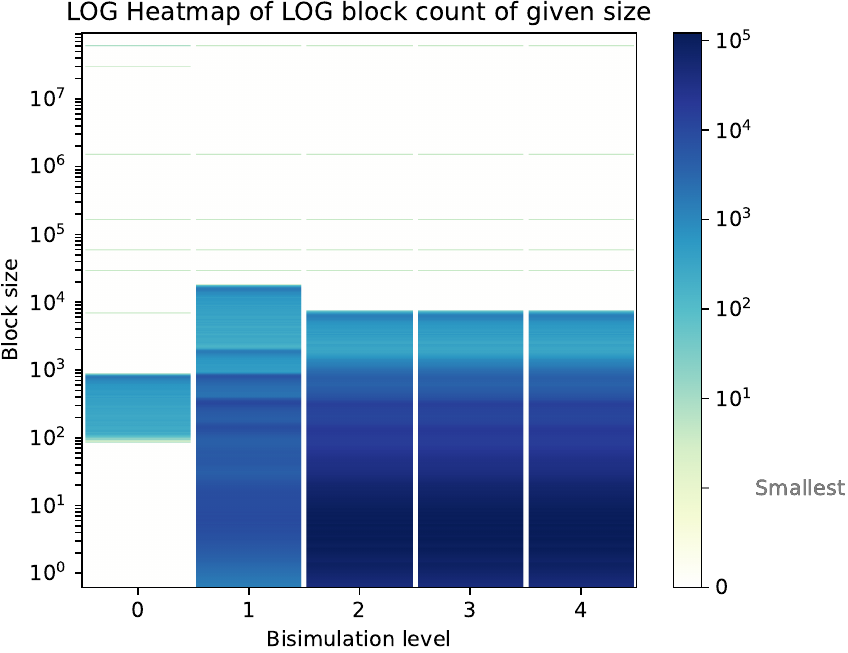}
        \caption{\textbf{Block Sizes BSBM-1B}}
        \label{fig:heatmap_BSBM1B}
    \end{subfigure}
    \begin{subfigure}{.32\textwidth}
        \centering
        \includegraphics[height=4.0cm]{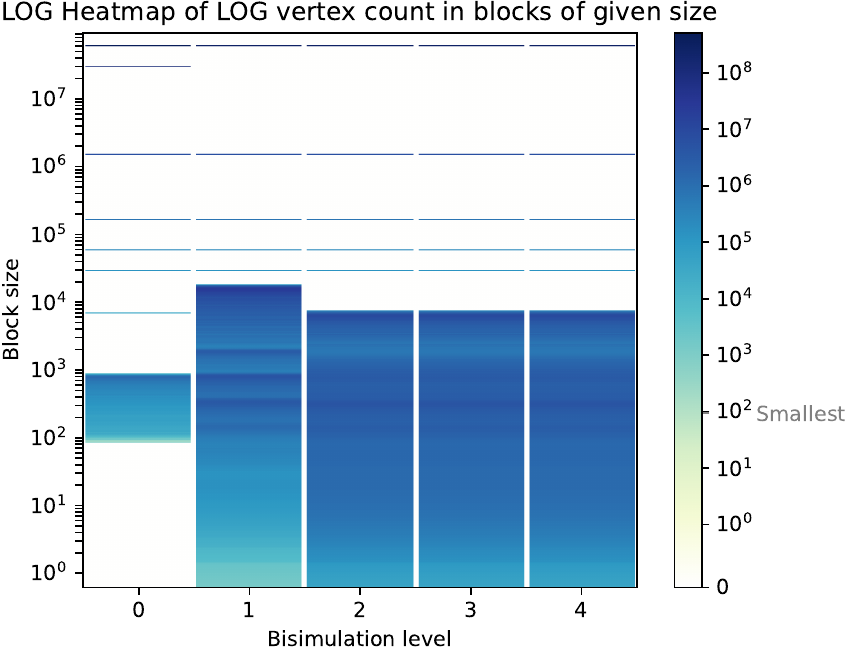}
        \caption{\textbf{Vertex Distribution\@ BSBM-1B}}
        \label{fig:heatmap_vertex_BSBM1B}
    \end{subfigure}
    \caption{\emph{Left column:} A log (vertical) plot of three statistics at each bisimulation level: the number of blocks that were refined, the total number of vertices in those blocks, and the number of singleton blocks. \emph{Middle column:} A Kernel density estimation based heatmap of block sizes at each bisimulation level. The \emph{Smallest} tick indicates the smallest non-zero value. \emph{Right column:} Same as middle, but scaled for vertices.}
    \label{fig:results}
\end{figure*}

The bar charts in the left column of Figure~\ref{fig:results} show how the vertex partitions developed throughout the levels for the datasets BTC2014 and BSBM-1B. 
We observe that the number of singletons increases rapidly (note the log-scale) for the first few levels, after which there is no noticeable increase. Both datasets show this phenomenon, despite their varying depths.
The number of refined blocks also shows a clear pattern. At the very start, it increases, after which it tends to reduce, with BTC2014 showing some visible, but limited, increases at deeper levels.
The number of vertices involved in refined blocks follows a similar trend, but it does not increase initially and it is always several orders of magnitude larger.

We can also make some observations from the heat maps in Figure~\ref{fig:results}. Note that the middle column shows block counts (colour) of different sizes (vertical axis) at different bisimulation levels (horizontal axis), while the right column uses colour to indicate the number of vertices in blocks of a specific size. The middle column makes it easy to see how the distribution of block sizes evolves, whereas the right column makes it easy to see in what size of block most vertices end up.

Interestingly, for both datasets, the distribution over block sizes does not have any noticeable change after only a few steps.
Another interesting result is that, for all datasets, the right column shows that vertices are relatively uniformly spread across the different block sizes, except that we do not have blocks for every larger size.

\section{Discussion}
\label{sec:discussion}

Graphs often do have repeating structures, even to the point where structural summaries are orders of magnitude smaller than the input graph \cite{DBLP:journals/tcs/BlumeRS21}.
From our experiments, it is surprising that the condensed summaries often do not increase in size at all and actually considerably compress their input. For synthetic, rule-based graphs, this might still be expected, as the algorithms that generate them typically introduce repeated structure, which bisimulation can exploit. For the natural graphs, this is less obvious.

While we have shown that condensed summaries are not necessarily smaller than uncondensed ones, compared to the input graph (they may grow up to $2n-1$ vertices for an $n$-vertex graph, as per section~\ref{sec:condensed}), it is not entirely unexpected that they do not reach our proven bound in practice. 
After all, to reach this upper bound a graph should have no bisimilar vertices, in order to reach the maximum number of leaf nodes required by our proof.

The time and memory instrumentation clearly show that our algorithm is suitable for large graphs, with the caveat that very large graphs (>10 billion edges) require more than 1 TiB of RAM.

We did find for all tested graphs that higher bisimulation levels exhibit less change than earlier ones. This is not surprising, since at higher bisimulation levels, most vertices are likely already distinguished from each other. Condensation is particularly effective at these levels, since most blocks do not change. This also serves as an explanation for our high condensation factors.
The reduction in change at higher levels is particularly noticeable when comparing the two Laundromat datasets (with and without RDF lists).
It indicates that most of the bisimulation levels beyond the $1,268$ of the Laundromat without lists are dominated by a few (RDF) lists. These lists split off one singleton at a time at each step of the bisimulation.

Aside from less change at higher depths, we found that the depth itself is often much lower than our condensed and uncondensed bounds (a depth of $n$ for an $n$-vertex graph, as described in Section~\ref{sec:condensed}). This is not surprising, as those bounds assume that no vertices are bisimilar. While this result leads to considerable differences in size for the uncondensed summary, it has limited effect on the condensed summary, as it does not grow with duplicate blocks. For example, we can see that despite the Laundromat without lists having a much lower depth than the version with lists, the condensed summary still has a similar number of vertices and edges.

While we did see a reduction in graph size for all datasets, there are still fluctuations in the amount of reduction. Expectedly, we see that the synthetic graphs reduce the most, likely due to the simple, rule-based generators producing repeated structures that merge under bisimulation. More surprising is the fact that DBpedia reduced substantially less than all the other datasets. 
This may be because DBpedia is less uniform and consistent. 

\section{Related Work}
\label{sec:related_work}

Our approach to graph summarization firmly places us in the domain of bisimulation-based summaries and indices. One of the first works in this domain is Goldman and Widom's DataGuides~\cite{Goldman_DataGuides}. Their method extracts vertex-labelled paths to create a summary of a given XML graph. While this method can work for simple graph structures, their Strong DataGuides suffer from a combinatorial explosion of paths for graphs with cycles.

\emph{Classical Work on Bisimulation.}
The $1$-Index was introduced by Milo and Suciu~\cite{DBLP:conf/icdt/MiloS99}. This index corresponds to the full backwards bisimulation over a vertex-labelled XML graph. This type of representation is bounded by the size of the original graph and does not suffer a combinatorial explosion.
Moving closer to our work, Kaushik \etal's $A(k)$-index \cite{DBLP:conf/icde/KaushikSBG02}, focuses on stratified $k$-bisimulation. 
They show that $k$-bisimulation summaries can be much smaller than full bisimulation, while still allowing efficient computation of regular path queries. In contrast to our work, they only focus on one chosen level of stratified bisimulation, while we allow for bisimulation up to $k=\infty$, and explicitly include information from all intermediate layers.
In their work on the $D(k)$-index \cite{Chen_Dk-index}, Chen \etal generalize the $A(k)$-index representation by allowing for variable levels of $k$ for each equivalence class. 
This allows to fit a summary to a given query load, where only crucial data is refined further. 
Because our approach encodes all levels in a single condensed summary, our encoding also allows for retrieving a quotient graph of mixed bisimulation levels.
Schätzle \etal~\cite{DBLP:conf/sigmod/SchatzleNLP13} shift the focus from XML to RDF. They introduce two stratified algorithms: one fully sequential SQL-based algorithm and one distributed algorithm based on MapReduce. They demonstrate that the latter algorithm is effective even on web-scale datasets. 
Our experiments show that, given sufficient memory, these scales can be achieved without the need for parallelization, let alone distribution.

\emph{Scalable Graph Summarization.}
FLUID provides a general-purpose language to flexibly define and scalably compute various graph summaries in a single framework~\cite{DBLP:conf/cikm/BlumeRS20}.
Rau et\,al.~\cite{rauetal-kbisim-icgt2023} showed that a generic approach like FLUID does not have a disadvantage to specific algorithmic solutions when computing $k$-bisimulations for large graphs given $k \le 5$. 
Another direction is (incremental) subgraph indexing, such as TipTap~\cite{tiptap2021}, which provides an algorithm to count occurrences of certain subgraphs in large, evolving graphs by approximating the most frequent $k$-vertex subgraphs.
Tesseract~\cite{DBLP:conf/eurosys/BindschaedlerML21} is another graph mining algorithm for evolving graphs, providing compression based on the assumption that graph changes mostly affect a local neighbourhood and that only a few graph updates need to be detected.
Finally, MIRAGE computes frequent graph patterns in the computational tree of an input graph~\cite{DBLP:conf/iclr/GuptaMKR24}, allowing more efficient training of neural models.

\emph{Parallel Graph Summarization.}
Luo et\,al.~\cite{DBLP:conf/cikm/LuoFHWB13} propose a distributed, disk-based model for graph summarization, considering a classical forward $k$-bisimulation.
An approach to parallel bisimulation computation is proposed by Martens et\,al.~\cite{DBLP:conf/facs2/0001GHHW21} using GPU clusters.
Lastly, Blume et al.~\cite{DBLP:journals/es/BlumeRRS26} developed different parallel algorithms for a shared-memory multi-CPU machine.

\emph{Relation to Graph Compression and Contraction.}
It is important to clarify that graph summarization is different from related concepts such as graph compression~\cite{DBLP:conf/www/ShinG0R19,DBLP:conf/kdd/KoKS20}, which compute a lossless compression together with a correction set that allows recovery of the original graph. 
There are also lossy variants of graph compression~\cite{DBLP:conf/bigdataconf/HajiabadiST22}.
Graph contraction~\cite{FLLL2022:hierarchical,FLLL2021:contraction} deals with identifying common (hierarchical) structures in graphs in order to provide a more compact representation. 

\section{Limitations and Future Work}
First, we do not consider parallelism unlike Schätzle et al.~\cite{DBLP:conf/sigmod/SchatzleNLP13} and Blume et al.~\cite{Blume_Incremental}.
We did show that our algorithm can scale to very large graphs, but it is likely that 
a further speedup can be gained when iterating in parallel over the (dirty) blocks and the vertices therein.
Second, we only test our method on stratified forward bisimulation, but our condensed summary can represent any vertex partition refinement. Future research could focus on finding suitable alternatives for the partitioning function. We do argue that it is irrelevant whether a forward or backward bisimulation is considered, as one can be obtained by inverting the directions of the graph's edges.
In this context, we note that our condensed data structure is not limited to stratified bisimulation, and could also be applied to any partition refinement scheme, such as Weisfeiler--Leman equivalence~\cite{WL1968}.
Last, our results still show variance in the level of compression between different datasets. While it is quite clear why synthetic graphs compress well, there is still room left to analyze why some natural datasets (e.\,g., DBpedia) compress less.
We found that the level of compression, provided by the condensed summary, can vary substantially for different datasets.
This suggests that we should be cautious that some graphs in practice may reduce minimally or possibly even increase in size when converted into a condensed summary. 
For example, path graphs will increase in size when turned into a condensed summary.

\section{Conclusion}
\label{sec:conclusion}

We have introduced a data representation and accompanying algorithm for encoding all levels of a $k$-bisimulations into a single, condensed graph. We have also proven that compared to an uncondensed representation \cite{DBLP:journals/tcs/BlumeRS21}, our condensed summaries retain the same information, while also typically being much smaller. Furthermore, the compactness of the representation and the speed of the algorithm allowed us to compute and analyze the full $k$-bisimulation of graphs with tens of billions of nodes with a fixed point~$k$, sometimes in the thousands. The results of these experiments also offer insight into how bisimulation behaves for large graphs at deeper levels. Most notably, we found that blocks repeat often enough between bisimulation levels that a condensed summary is in practice smaller than the original graph, whereas an equivalent, uncondensed representation often is much larger than the original graph.

\section*{AI Disclosure Statement}
Some of the code has been rewritten from C++ to Rust, with help of generative AI. We have thoroughly analyzed the code, to make sure the condensed summaries in Rust matched their counterparts in C++. The final results were produced by the Rust version.

\bibliography{sample-base,related-work-ansgar}

\end{document}